\documentclass[pdflatex,iicol,sn-mathphys,Numbered]{sn-jnl}

\usepackage{ifthen} 
\newboolean{pdflatex}
\setboolean{pdflatex}{true} 

\newboolean{articletitles}
\setboolean{articletitles}{true} 

\newboolean{uprightparticles}
\setboolean{uprightparticles}{false} 
\usepackage{comment} 

\usepackage{xcolor}
\usepackage{tikz-feynman}
\tikzfeynmanset{compat=1.1.0}

\usepackage{xspace}
\xspaceaddexceptions{(,^,_,[}  

\usepackage{graphicx} 
\usepackage{color}
\usepackage{colortbl}
\graphicspath{{./figs/}} 

\usepackage{amsmath} 
\usepackage{amssymb}
\usepackage{amsfonts}
\usepackage{upgreek} 
\usepackage{booktabs}
\usepackage{multirow}
\usepackage{textcomp} 
\usepackage{manyfoot} 

\newcommand{\jpsi}{\ensuremath{J/\psi\/}\xspace}
\newcommand{\singlet}{\ensuremath{{}^{3}S_{1}^{(1)}}\xspace}
\newcommand{\octetSone}{\ensuremath{{}^{3}S_{1}^{(8)}}\xspace}
\newcommand{\octetSzero}{\ensuremath{{}^{1}S_{0}^{(8)}}\xspace}
\newcommand{\octetP}{\ensuremath{{}^{3}P_{J}^{(8)}}\xspace}
\newcommand{\as}{\ensuremath{\alpha_{s}\/}\xspace}
\newcommand{\order}{\ensuremath{\mathcal{O}}}
\newcommand{\pt}{\ensuremath{p_{\mathrm{T}}}\xspace}
\def\pythia {\mbox{\textsc{Pythia}}\xspace}

\newcommand{\secref}[1]{Sect.~\ref{#1}}
\newcommand{\figref}[1]{Fig.~\ref{#1}}
\newcommand{\tabref}[1]{Tab.~\ref{#1}}

\newcommand{\spt}{\ensuremath{\mathrm{sPT}}\xspace}
\newcommand{\TO}{\ensuremath{\mathrm{TO}}\xspace}
\newcommand{\TRANS}{\ensuremath{\mathrm{TRANS}}\xspace}
\newcommand{\UE}{\ensuremath{\mathrm{UE}}\xspace}
\newcommand{\HR}{\ensuremath{\mathrm{HR}}\xspace}
\newcommand{\UEHR}{\ensuremath{\mathrm{UE}+\mathrm{HR}}\xspace}
\newcommand{\Rad}{\ensuremath{\mathrm{OR}}\xspace}
\newcommand{\ISOL}{\ensuremath{\mathrm{ISOL}}\xspace}
\newcommand{\Nch}{\ensuremath{N_{\mathrm{ch}}}\xspace}
\newcommand{\drcone}{\ensuremath{\Delta r}\xspace}
\newcommand{\ptjpsi}{\ensuremath{\pt(\jpsi)}\xspace}
\newcommand{\one}{[1]}
\newcommand{\eight}{[8]}

\makeatletter\newcommand{\nomathindent}{\setlength{\@mathmargin}{0pt}}\makeatother

\newcommand{\ho}{\textsc{Helac}-\textsc{Onia}\xspace}
\begin{document}

\title[Activity around J/psi mesons as a probe of their production mechanism]{
Activity around \jpsi mesons as a probe of their production mechanism}

\author*[1,2]{\fnm{Lidia} \sur{Carcedo Salgado}}\email{lidia.carcedo.salgado@cern.ch}
\author[1]{\fnm{Cibrán} \sur{Santamarina Ríos}}
\author[2]{\fnm{Charlotte} \sur{Van Hulse}}

\affil[1]{\orgdiv{Instituto Galego de Física de Altas Enerxías (IGFAE)}, \orgname{Universidade de Santiago de Compostela}, \orgaddress{\city{Santiago de Compostela}, \country{Spain}}}
\affil[2]{\orgname{Vrije Universiteit Brussel (VUB)}, \orgaddress{\city{Brussels}, \country{Belgium}}}







\abstract{
In non-relativistic quantum chromodynamics (NRQCD), the hadronic activity around a quarkonium is expected to depend on its production mechanism, since a heavy-quark pair produced in a color-octet state must emit soft gluons to neutralize its color. The possibility to exploit this in order to characterize the production mechanism is studied at generator level for direct \jpsi production in proton--proton collisions at $\sqrt{s}=13$~TeV, using two samples generated at lowest order in NRQCD with \ho and \pythia, one from a color-singlet and one from a color-octet $c\bar{c}$ pair, in an acceptance that mimics that of the LHCb experiment. The activity is characterized with charged particles inside a cone centered on the \jpsi and two cones transverse to it. The scalar sum of the transverse momenta of the charged particles in the cone centered on the \jpsi gives the best separation between the two generated simulation samples. Its separation power grows with the \jpsi transverse momentum, as the octet radiation becomes more collimated. However, a non-negligible part of this radiation reaches the transverse cones. These cones are therefore not a neutral estimate of the activity independent of the production mechanism. For this reason, a measurement of the scalar-sum distributions in the cones centered on and transverse to the \jpsi is proposed, to be compared directly with production models implemented in Monte-Carlo simulations.

\medskip
\noindent\textit{Submitted to The European Physical Journal A}
}


\maketitle

\section{Introduction}
\label{intro}

The production of quarkonia, bound states of heavy quark-antiquark pairs, is one of the puzzles in Quantum Chromodynamics (QCD). Despite decades of theoretical and experimental efforts, the mechanisms governing their formation remain incompletely understood. The difficulty arises from the interplay between per\-tur\-ba\-tive QCD, which describes the short-distance creation of the heavy-quark pair, and non-per\-tur\-ba\-tive processes that govern its long-dis\-tance evolution into a physical bound state.

Several theoretical frameworks have been developed to describe this transition, each using a different factorization of the aforementioned short- and long-distance effects. The proposed production models include the CEM~\cite{cem1,cem2}, the Color Singlet Model (CSM)~\cite{csm1_Chang:1979nn,csm2_Baier2:1981uk,csm3_Baier:1983va} and Non-Relativistic QCD (NRQCD) \cite{nrqcd}, which encompasses the Color Octet Mechanism (COM). At large transverse momentum, the production is most naturally described by the fragmentation-function ap\-proach~\cite{frag_1,frag_2}.
As will be discussed, these frameworks differ not only in the quantum numbers assigned to the heavy-quark pair at short distances, but also in the nature and amount of soft-gluon radiation expected during hadronization. This has direct consequences for the hadronic activity surrounding the produced quarkonium.

Experimental studies of quarkonium production have traditionally focused on differential cross sections and polarization measurements (for reviews, see Refs.~\cite{Andronic_2016,LANSBERG20201}). While these observables provide valuable constraints, they have proven insufficient to unambiguously discriminate between production mechanisms. It is therefore crucial to investigate complementary observables that are sensitive not only to the kinematics of the quarkonium, but also to that of the particles produced in association with it~\cite{Kraan:2008hb}.

A particularly well-motivated class of observables exploiting the surrounding hadronic activity is based on quarkonia produced within jets. The LHCb and CMS collaborations have measured \jpsi production inside jets, focusing on the transverse momentum fraction carried by the \jpsi, $z = \ptjpsi / \pt(\mathrm{jet})$~\cite{LHCb:2017llq,CMS:2021puf}. Although fixed-order NRQCD predictions from \pythia~\cite{pythia8} were initially in tension with the observed $z$ distributions, subsequent analyses, incorporating Fragmenting Jet Functions (FJF) and Gluon Fragmentation Improved Pythia (GFIP), showed that NRQCD can accommodate the LHCb data~\cite{Bain:2017wvk}. More recently, LHCb has extended these studies to $\psi(2S)$ and $\chi_{c1}(3872)$~\cite{LHCb:2024ybz}, where \pythia again fails to reproduce the data. 

In a different approach, quarkonium production has also been studied as a function of event multiplicity across several collision systems (see, e.g., \cite{mult_dep_alice,mult_dep_phenix}). These measurements show increasing quarkonium yields with rising multiplicity, suggesting that quarkonium production is sensitive to the overall activity of the event, and pointing to a non-trivial interplay between hard and soft processes.

The purpose of this work is to propose observables sensitive to the hadronic activity related to the quarkonium production mechanism, to evaluate how well the observables separate this activity from the rest of the activity in hadronic collisions, and to propose a measurement.
This is studied for the \jpsi in a simplified simulated scenario based on NRQCD and designed to reproduce the acceptance of the LHCb experiment~\cite{LHCb1,LHCb2}. Two samples of direct \jpsi production in proton--proton collisions at $\sqrt{s}=13$~TeV are simulated, corresponding to two production configurations that differ in the amount of radiation accompanying the \jpsi.

The value of this controlled setup is that the origin of every particle is known, so the radiation related to the production mechanism can be separated from the rest of the activity. This allows observables sensitive to the radiation to be proposed and their limitations to be identified. 
Ref.~\cite{Kraan:2008hb} established with a detector-level simulation that the pattern of hadronic radiation around prompt quarkonia is itself a physics observable. The present study is complementary to it and takes this result as its starting point. It does not address the absolute amount of radiation predicted by the simulation, which relies on a simplified model. Instead, it addresses which observables best capture this radiation and what can be learned about it from them.

The paper begins in \secref{sec:theory} with a review of quarkonium production models and their radiation patterns. The simulation setup used for the present study is described in \secref{sec:our_sim}, and observables to characterize the hadronic activity around the \jpsi are introduced in \secref{sec:observables}. Their separation power and their limitations are examined in \secref{sec:sensitivity}, and a measurement is proposed in \secref{sec:application}. The main findings are summarized in \secref{sec:conclusions}.

\section{Theoretical background}
\label{sec:theory}

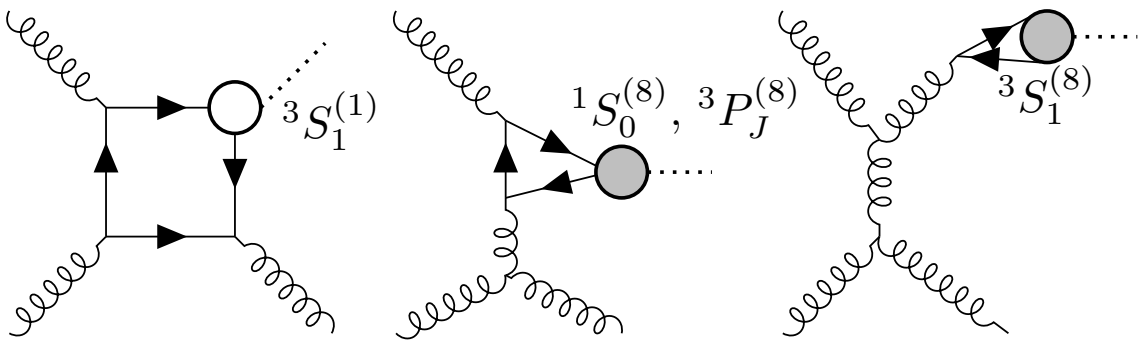
\begin{figure}
\centering
\resizebox{\columnwidth}{!}{
\begin{tikzpicture}
  \begin{scope}[shift={(-3.0, 0)}]
  \begin{feynman}
    \vertex (g1) at (-1.25,  1.25);
    \vertex (g2) at (-1.25, -1.25);
    \vertex (g3) at ( 1.25, -1.25);
    \vertex (a) at (-0.5,  0.5);
    \vertex (b) at ( 0.5,  0.5);
    \vertex (c) at ( 0.5, -0.5);
    \vertex (d) at (-0.5, -0.5);
    \diagram*{
      (a) -- [fermion] (b),
      (b) -- [fermion] (c),
      (d) -- [fermion] (c),
      (a) -- [anti fermion] (d),
      (g1) -- [gluon] (a),
      (g2) -- [gluon] (d),
      (g3) -- [gluon] (c),
    };
    \draw[dotted, thick] (b) ++(0.2, 0.0) -- ++(0.5, 0.5);
    \draw[thick, fill=white] (b) ellipse (0.2 and 0.2);
    \node at (1.25, 0.4) {${}^3S_1^{(1)}$};
  \end{feynman}
  \end{scope}
  \begin{scope}[shift={(0.0, 0.0)}]
  \begin{feynman}
    \vertex (g1) at (-1.25,  1.25);
    \vertex (g2) at (-1.25, -1.25);
    \vertex (g3) at ( 0.5, -1.25);
    \vertex (b) at (-0.4, -0.8);
    \vertex (a) at (-0.4,  0.4);
    \vertex (d) at (-0.4, -0.2);
    \vertex (c) at ( 0.4,  0.0);
    \diagram*{
      (g2) -- [gluon] (b),
      (g3) -- [gluon] (b),
      (b)  -- [gluon] (d),
      (g1) -- [gluon] (a),
      (a) -- [fermion] (c),
      (c) -- [fermion] (d),
      (d) -- [fermion] (a),
    };
    \draw[thick, fill=lightgray] (c) ++(0.1, 0.0) ellipse (0.2 and 0.2);
    \draw[dotted, thick] (c) ++(0.30, 0.0) -- ++(0.5, 0.0);
    \node at (1.0, 0.5) {\({}^1S_0^{(8)},\, {}^3P_J^{(8)}\)};
  \end{feynman}
  \end{scope}
  \begin{scope}[shift={(3.0,0.0)}]
  \begin{feynman}
    \vertex (g1) at (-1.25,  1.25);
    \vertex (g2) at (-1.25, -1.25);
    \vertex (g3) at ( 0.5, -1.25);
    \vertex (g4) at ( 0.1, 0.9);
    \vertex (vt) at (-0.5,  0.25);
    \vertex (vb) at (-0.5, -0.5);
    \vertex (q1) at ( 0.75,  1.25);
    \vertex (q2) at ( 0.75,  0.85);
    \diagram*{
      (g1) -- [gluon] (vt),
      (g2) -- [gluon] (vb),
      (vb) -- [gluon] (g3),
      (vt) -- [gluon] (vb),
      (vt) -- [gluon] (g4);
      (g4) -- [fermion] (q1),
      (g4) -- [anti fermion] (q2),
    };
    \draw[thick, fill=lightgray] (0.80, 1.05) ellipse (0.2 and 0.2);
    \draw[dotted, thick] (1.0, 1.05) -- ++(0.5, 0.0);
    \node at (0.80, 0.6) {\({}^3S_1^{(8)}\)};
  \end{feynman}
  \end{scope}
\end{tikzpicture}
}
\caption{Feynman diagrams at LO in \as, $\mathcal{O}(\as^{3})$, for the hadroproduction of ${}^3S_1$ quarkonia. Gray blobs represent color-neutralizing soft-gluon emissions.}
\label{fig:feynman}
\end{figure}

The three production models introduced above differ in how they treat the color state of the heavy-quark pair at the moment of production.
The CEM assumes that any heavy-quark pair with an invariant mass below the open-heavy-flavor threshold can hadronize into a quarkonium state, with the color neutralization mechanism absorbed into a universal non-perturbative constant $F_{\mathcal{Q}}$.
In the CSM, the pair is created in a color-singlet (CS) state with the same quantum numbers as the final quarkonium, implying that no further soft-gluon emission is needed during hadronization.
NRQCD provides a framework in which the quarkonium state is expanded as a series of Fock states with different color and angular-momentum quantum numbers. The pair can thus be created either in a CS state or in a color-octet (CO) state. In the CO case, the pair carries a net color charge at short distances and neutralizes it through soft-gluon emission, a non-perturbative transition encoded in the long-distance matrix elements (LDMEs). 

These differences in color treatment have direct consequences for the hadronic activity surrounding the produced quarkonium. Since in the CEM the color neutralization is absorbed into $F_{\mathcal{Q}}$, the model makes no prediction for the associated gluon radiation.
The CSM, by construction, requires the absence of soft-gluon emission for color neutralization at the non-perturbative transition. 
The quarkonium thus appears in isolation, with no additional hadronic activity beyond the underlying event and the products of the rest of the hard interaction.
In contrast, NRQCD predicts an enhancement of hadronic activity, driven by the soft-gluon emission required to neutralize the color of CO intermediate states.

In the rest of this section, the production of \jpsi mesons within NRQCD is discussed in more detail. The choice of this framework for the present study is motivated by the nature of the effect being probed. The hadronic activity of interest, the soft gluon radiation emitted while a colored $c\bar{c}$ pair neutralizes its color, is a feature of the COM in NRQCD. It has no counterpart in the CSM, nor is it explicit in the CEM. The \jpsi is chosen as the state of interest because it is the most copiously produced charmonium state and the most cleanly reconstructed.

Quarkonium states are labeled using the spectroscopic notation ${}^{2S+1}L_J$, where $S$ is the total spin of the heavy-quark pair, $L$ its orbital angular momentum, and $J$ its total angular momentum. \figref{fig:feynman} shows the NRQCD Feynman diagrams at lowest order (LO) in \as\xspace for the hadroproduction of ${}^3S_1$ quarkonia such as the \jpsi. For the intermediate $c\bar{c}$ pairs, a superscript $c$ is added to indicate the color representation, ${}^{2S+1}L_J^{(c)}$, with $c=1$ for CS and $c=8$ for CO states. In the CO diagrams, the gray blobs represent the non-perturbative hadronization of the $c\bar{c}$ pair into a physical color-singlet bound state, with its characteristic soft-gluon emission.

In the LO diagrams from \figref{fig:feynman}, the \jpsi is produced together with a single hard gluon and the two are back-to-back in the center-of-mass frame. 
At higher orders in \as, additional diagrams contribute for both CS and CO states. In these diagrams, a gluon fragments into the $c\bar{c}$ pair and further gluons are emitted collinearly to the \jpsi. 
These gluons carry significantly more energy than the soft gluons emitted in CO transitions. Therefore, while at LO a CO state is expected to be accompanied by more hadronic activity than a CS state, beyond LO a CS \jpsi can also be surrounded by substantial activity.

\section{Description of the simulation}\label{sec:our_sim}

This section describes how the simulation used in this work models \jpsi production and the soft-gluon emissions off CO states. The production is treated at LO in NRQCD and does not include the fragmentation contributions discussed in \secref{sec:theory}, so the energetic collinear gluons are absent. This is a reasonable approximation in the range studied here, $\ptjpsi<30$~GeV, where these contributions are not expected to dominate~\cite{frag_1,frag_2}.

The samples used in this work are produced in two stages. The hard process, that is, the short-distance creation of the $c\bar{c}$ pair in a definite color and spin state, is generated with \ho~\cite{Shao:2015vga} (version 2.7.6), while \pythia~\cite{pythia8} (version 8.309) builds the rest of the event around it. 

Two samples of \jpsi mesons produced in proton--proton collisions at $\sqrt{s}=13~\text{TeV}$ are simulated, one from a \singlet and one from a \octetSone configuration, hereafter referred to as singlet and octet, respectively. 
Simulating a single CO contribution is sufficient for this work, since \pythia models soft-gluon emission off CO states in the same way for \octetSone, \octetSzero and \octetP. Thus, the hadronic activity of interest does not depend on which CO intermediate state is simulated.


\subsection{Event generation setup}\label{sec:our_sim_setup}

\ho provides automated LO NRQCD calculations of quarkonium production. In both simulated samples the pair is produced through the gluon--gluon fusion process $g+g\to c\bar{c}+g$, with the CS and CO channels weighted by their LDMEs. Only direct \jpsi production, i.e., without feed-down from excited states, is considered. 
The resulting events are passed to \pythia, which handles the parton shower, hadronization, multi-parton interactions (MPIs) and interactions from the beam--beam remnants (BBR), and forces the \jpsi mesons to decay to two muons, with the branching fraction set to $5.961\times 10^{-2}$~\cite{PDG2024}. 

Among the processes handled by \pythia, MPIs play a central role in shaping the underlying event (UE) since they account for additional partons undergoing further scatterings, together with their associated initial- and final-state radiation. BBR originating from the leftover partons of the incoming protons that did not participate in any hard scattering or MPI further contribute to the UE. 

Several aspects of the UE physics cannot be derived from first principles and are instead governed by parameters that must be constrained from data. Since these parameters are correlated, they need to be tuned simultaneously. 
Among the tunable parameters, those most relevant to the UE are the ones governing MPIs: the cutoff scale below which the $2\to 2$ QCD cross section is regularized and which sets the softness of the MPIs, the parton distribution functions (PDFs), and the transverse overlap of the matter distribution inside the colliding protons. The corresponding values used in this work are summarized in~\tabref{tab:mpi_params}.

\begin{table}[t]
\centering
\begin{tabular}{p{0.25\linewidth} p{0.65\linewidth}}
\hline
Parameter & Value \\
\hline
PDF                      & CT09MCS~\cite{Lai:2009ne} \\
Cutoff scale             & $p_{\text{T}0}(\sqrt{s})=p_{\text{T}0}^{\text{ref}} (\sqrt{s}/\sqrt{s_0})^{\epsilon}$, with $p_{\text{T}0}^{\text{ref}}=2.74229$~GeV, $\sqrt{s_0}=7$~TeV and $\epsilon=0.238$ \\
Impact parameter profile & simple Gaussian \\
\hline
\end{tabular}
\caption{MPI-related parameters relevant to the modeling of the underlying event in this work.}
\label{tab:mpi_params}
\end{table}

\subsection{Activity classes}\label{sec:activity_classes}

The activity produced in a singlet event can be classified into two categories. The first one corresponds to the activity originating from the shower of the gluon emitted back-to-back with the $c\bar c$, hereafter referred to as hard radiation (\HR). The second class comprises any particle in the collision not directly associated with the hard process, that is, the \UE.

In the octet sample, there is a third class of activity, the octet radiation (\Rad), defined as the particles produced by the gluons emitted off the $c\bar c (8)$ pair to neutralize its color.
In \pythia, this is modeled by letting the CO state evolve under the timelike QCD parton shower, where it radiates through a splitting kernel $P(a\to bc)$, with $a$, $b$ and $c$ denoting partons. In this way the competing effects of unbound heavy-quark pairs acquiring binding through gluon emission and semi-bound states being broken apart by further radiation are approximated.

In the present simulation, the CO state is showered with the splitting kernel $P(q \to qg)$, multiplied by a configurable prefactor set here to $2$. This value accounts for the two quarks of the $c\bar{c}$ pair, so that the effective splitting is $2\times P(q\to qg)$. This factor directly affects the hadronic activity surrounding the final-state quarkonium: Ref.~\cite{Cooke:2023ldt} shows that doubling it again, to a nonphysical value of 4, causes the $c\bar c (8)$ to radiate significantly more.\footnote{From \pythia 8.310 onward, the choice of splitting kernel itself has also been made configurable, with three options available: disallow octet radiation entirely, treat the octet state as a massive gluon ($g \to gg$), or treat it as a heavy-flavor quark ($Q \to Qg$) with a prefactor of 2. The CO state radiates even more with the $g \to gg$ splitting~\cite{Cooke:2023ldt}.} 

The octet-radiation configuration used here is the least radiating one among those with a physically meaningful prefactor. It therefore provides a conservative test of the proposed observables: the sensitivity to the octet radiation reported later is a lower bound, which a scenario with more radiation could only improve.

After the shower, each CO state decays isotropically to the corresponding physical quarkonium and a gluon. To guarantee this transition, CO states are required to have slightly larger masses than their corresponding physical states. This mass splitting is a purely technical parameter, set by default to $200~\text{MeV}$.

\subsection{The hadronic activity}\label{sec:hadronic_activity}

In the remainder of the paper, the hadronic activity of the pseudo-experiment is studied using only final-state charged particles, since, in an experimental scenario, these are reconstructed from tracking information with a momentum resolution better than that achievable for neutral particles.
To mimic the fiducial acceptance of the LHCb spectrometer, the \jpsi mesons are initially required to lie in the range $2.0<\eta(\jpsi)<4.5$. This follows the LHCb acceptance for the $\jpsi\to\mu^+\mu^-$ decay, here expressed in pseudorapidity since the cones used to characterize the activity are defined in the $(\eta,\phi)$ plane.
This range is further reduced in \secref{sec:cone_scan}, so that the cones are fully contained in it. For the charged particles, only those with $2<\eta<5$, total momentum $p>2$~GeV and transverse momentum $\pt>100$~MeV are kept. Decay muons originating from the \jpsi are excluded from the set of final-state particles used to characterize the hadronic activity. 
To identify \HR and \Rad, the partons produced in the consecutive splittings are followed through the shower until they fragment into final-state particles. The \UE consists of the final-state particles not associated with \HR or \Rad.

\begin{figure}
    \centering
    \includegraphics[width=0.8\linewidth]{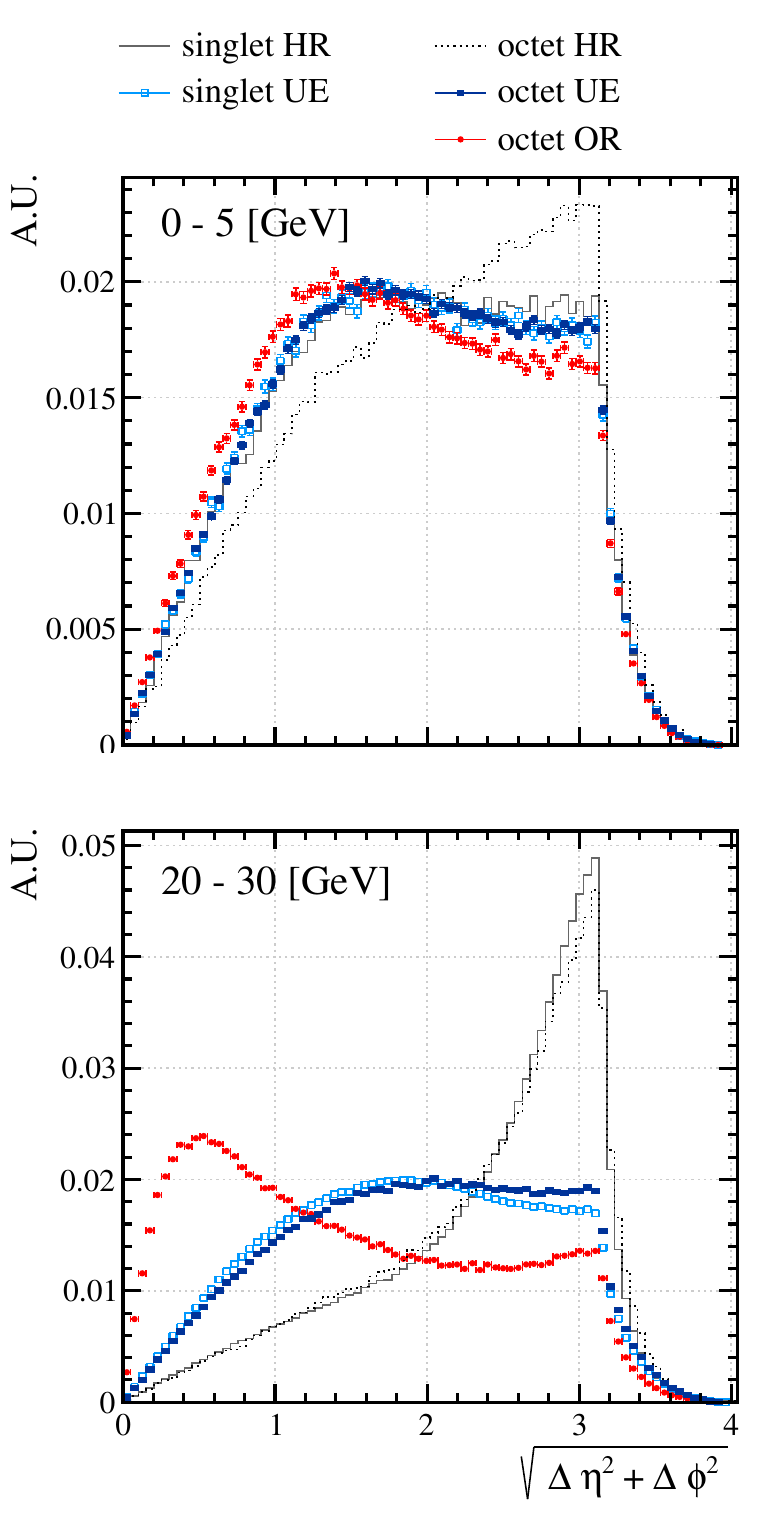}
    \caption{Distance in the $(\eta,\phi)$ plane between the \jpsi and each considered final-state particle in singlet (open markers and solid lines) and octet (filled markers and dashed lines). Top for $\ptjpsi \in 5\text{--}10~\text{GeV}$ and bottom $\ptjpsi \in 20\text{--}30~\text{GeV}$. The activity is split into \HR~(gray and black lines), \UE~(blue square markers) and, in the octet samples, \Rad~(red circles).}
    \label{fig:particles_distance}
\end{figure}

\figref{fig:particles_distance} shows the distance in the pseudorapidity and azimuthal angle plane, $\sqrt{\Delta\eta^2+\Delta\phi^2}$, between the \jpsi and final-state charged particles from each activity class for the singlet and octet samples at low \ptjpsi, $5\text{--}10$~GeV, and high \ptjpsi, $20\text{--}30$~GeV.

At low \ptjpsi, \HR peaks near the back-to-back region ($\sim \pi$) in the octet sample, while in the singlet sample it follows a distribution similar to that of the \UE. The \Rad distribution is also similar to that of the \UE, with only a slight shift toward smaller distances. At high \ptjpsi, the \HR distributions in both samples peak near the back-to-back region. \Rad peaks at small distances ($\sim 0.5$), as a more energetic $c\bar{c}{(8)}$ radiates more collimated gluons. The \UE behaves similarly in both samples and across both \ptjpsi intervals, as expected from its uncorrelated nature.

\section{Definition of observables}\label{sec:observables}

With the final-state particles of interest selected, suitable observables can now be defined to characterize the hadronic activity around the \jpsi mesons.

\subsection{Cones and notation}\label{sec:notation}

The hadronic activity is characterized by defining cones of radius $R$ in the pseudorapidity and azimuthal angle plane. A particle is assigned to a cone when its distance to the cone axis, $\sqrt{\Delta\eta^2+\Delta\phi^2}$, is smaller than $R$. A first cone is centered on the \jpsi direction and is referred to as the toward (\TO) cone. 
Besides \Rad in octet samples, the \TO cone receives contributions from \UE and, to a lesser extent, from \HR. To estimate the size of these two contributions, two additional cones are introduced.
These are placed transverse to the \jpsi in the azimuthal plane, following the approach of \UE measurements at hadron colliders~\cite{UE1_CDF:2001onq,UE2_CMS:2010rux,UE3_Kulchitsky:2016tji,UE4_ALICE:2019mmy,UE5_ATLAS:2017blj}.
The two resulting cones are labeled transverse-plus (TP) and transverse-minus (TM), depending on whether $\pi/2$ is added to or subtracted from the \jpsi azimuthal angle. 
Since the two transverse cones are equivalent by construction, their average is taken event by event as a single estimator and denoted by \TRANS.


The following notation is used throughout the text. For a generic observable $X$, its value measured in a cone $C$, with $C$ being \TO or \TRANS, is written as $X^{[i]}(C)$, where the optional superscript $i$ denotes the singlet $\one$ or octet $\eight$ sample. For observables that are additive over the particles contained in the cone, the value measured in a cone $C$ splits into three contributions corresponding to the three classes defined in \secref{sec:activity_classes}, 
\begin{equation}
    X(C) = X_{\UE}(C) + X_{\HR}(C) + X_{\Rad}(C).
    \label{eq:decomposition}
\end{equation}
By construction, $X_{\Rad}^{\one}(C)=0$, while $X_{\Rad}^{\eight}(C)\geq 0$. 

\subsection{Choice of the cone radius}\label{sec:cone_scan}

\begin{figure}
    \centering
    \includegraphics[width=1.0\linewidth]{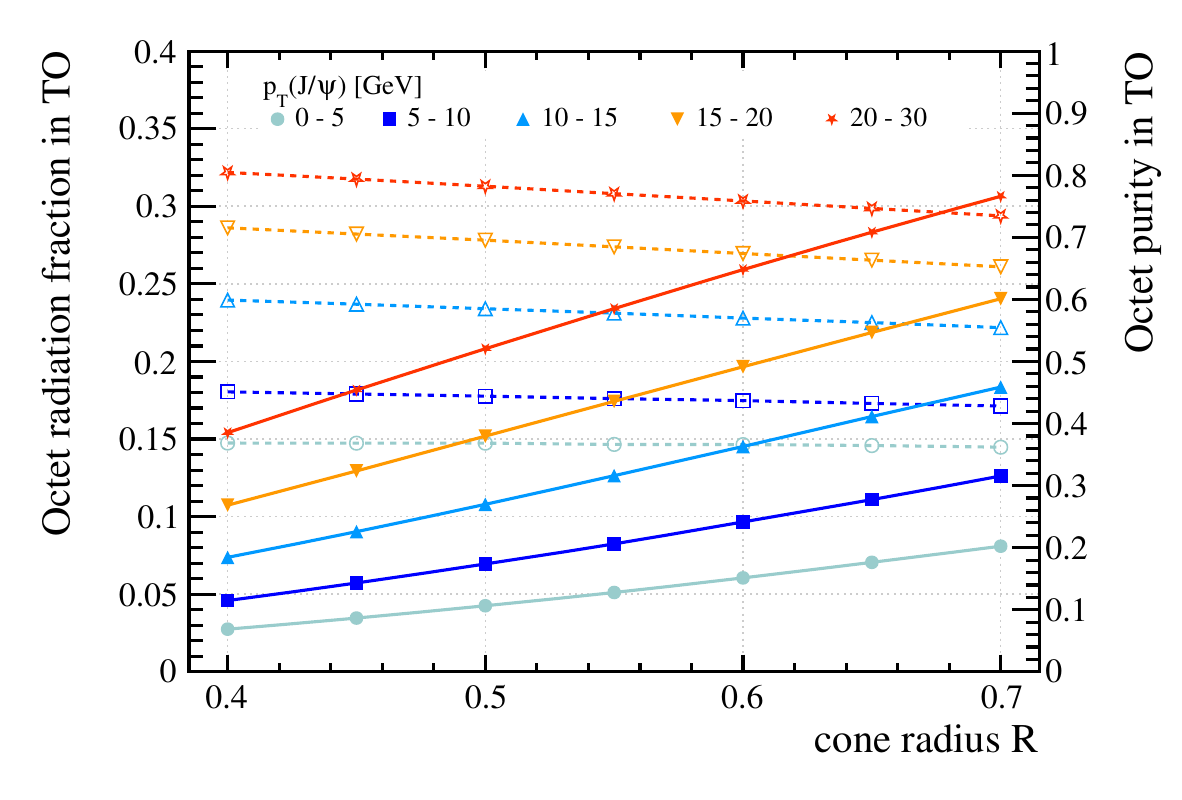}
    \caption{Fraction of octet radiation contained in the TO cone (left axis, full markers and solid lines) and purity of the TO cone (right axis, empty markers and dashed lines), as a function of the cone radius $R$, in intervals of $\ptjpsi~[\text{GeV}]$: $0\text{--}5$ circles, $5\text{--}10$ squares, $10\text{--}15$ triangles, $15\text{--}20$ inverted triangles, $20\text{--}30$ stars.}
    
    \label{fig:cone_scan}
\end{figure}

The cone radius $R$ is chosen through a scan in the range $0.40\text{--}0.75$ and the examination of two \Rad sensitive quantities. The first of these characterizes the fractional octet radiation in the \TO cone through the ratio of the scalar sum of the \pt of the charged particles from octet radiation inside the cone to that of all octet-radiation charged particles in the event. The second characterizes the purity of octet radiation inside the \TO cone by considering the  ratio of the scalar sum of the \pt of the charged particles originating from octet radiation to that of all charged particles in the \TO cone, again excluding the \jpsi decay muons. Both are shown in \figref{fig:cone_scan}.

The fraction of octet radiation contained in the \TO cone grows steadily with the cone radius, as larger cones collect emissions at wider angles. 
The purity, in turn, decreases only mildly over the scanned range, which indicates that the extra area added by a larger cone is populated by \Rad, \UE and \HR in proportions similar to those in the core, so that enlarging the cone collects more \Rad without diluting it much.
Taken alone, these two trends would favor the largest possible radius. However, requiring the cone to be fully contained in the \jpsi fiducial range imposes $\eta_{min} + R < \eta(\jpsi) < \eta_{max} - R$, so increasing the radius removes events with \jpsi mesons produced close to the edges of the acceptance. This loss grows quickly with the radius. When averaged over the \ptjpsi range studied, the fraction of \jpsi mesons whose cone falls entirely in the acceptance drops from about $77\%$ at $R=0.4$ to $51\%$ at $R=0.7$. 
The value $R=0.6$ is adopted in the following as a compromise. This restricts the \jpsi mesons to $2.6<\eta(\jpsi)<3.9$ for the rest of the paper. With this range, the surviving fraction is between $56\%$ and $65\%$ depending on the $\ptjpsi$ interval.

\subsection{The observables}\label{sec:the_observables}

The activity inside a cone can be quantified through the following observables. The first is the number of charged particles it contains, $\Nch$. The second is the scalar sum of their transverse momenta, $\spt = \sum \pt$. Both are additive and therefore follow the decomposition of Eq.~\eqref{eq:decomposition}. The third is $\drcone$, defined as the distance in the pseudorapidity and azimuthal angle plane between the \jpsi momentum and the vector sum of the momenta of the particles contained in the cone. Unlike the previous two, $\drcone$ is not additive. 

Following the decomposition of Eq.~\eqref{eq:decomposition}, and assuming that the transverse cones estimate the \UE+\HR contribution to the toward cone, a fourth observable in which the transverse activity is removed from the toward one can be defined:
\begingroup\nomathindent 
\begin{equation}\label{eq:isol}
\begin{split}
    \spt(\ISOL) &= \spt(\TO) - \spt(\TRANS) \\
                &= \spt(\TO) - [\, \spt(\mathrm{TP}) + \spt(\mathrm{TM}) \,]/2.
\end{split}
\end{equation}
\endgroup
This observable aims to estimate the transverse momentum around the \jpsi meson after subtracting the \UE+\HR contributions. 

\section{Examination of the observables}\label{sec:sensitivity}

This section examines the proposed observables and aims to quantify how much information they carry for disentangling the quarkonium production channels.

\subsection{Separation power}\label{sec:auc}

\begin{figure}
    \centering
    \includegraphics[width=1.0\linewidth]{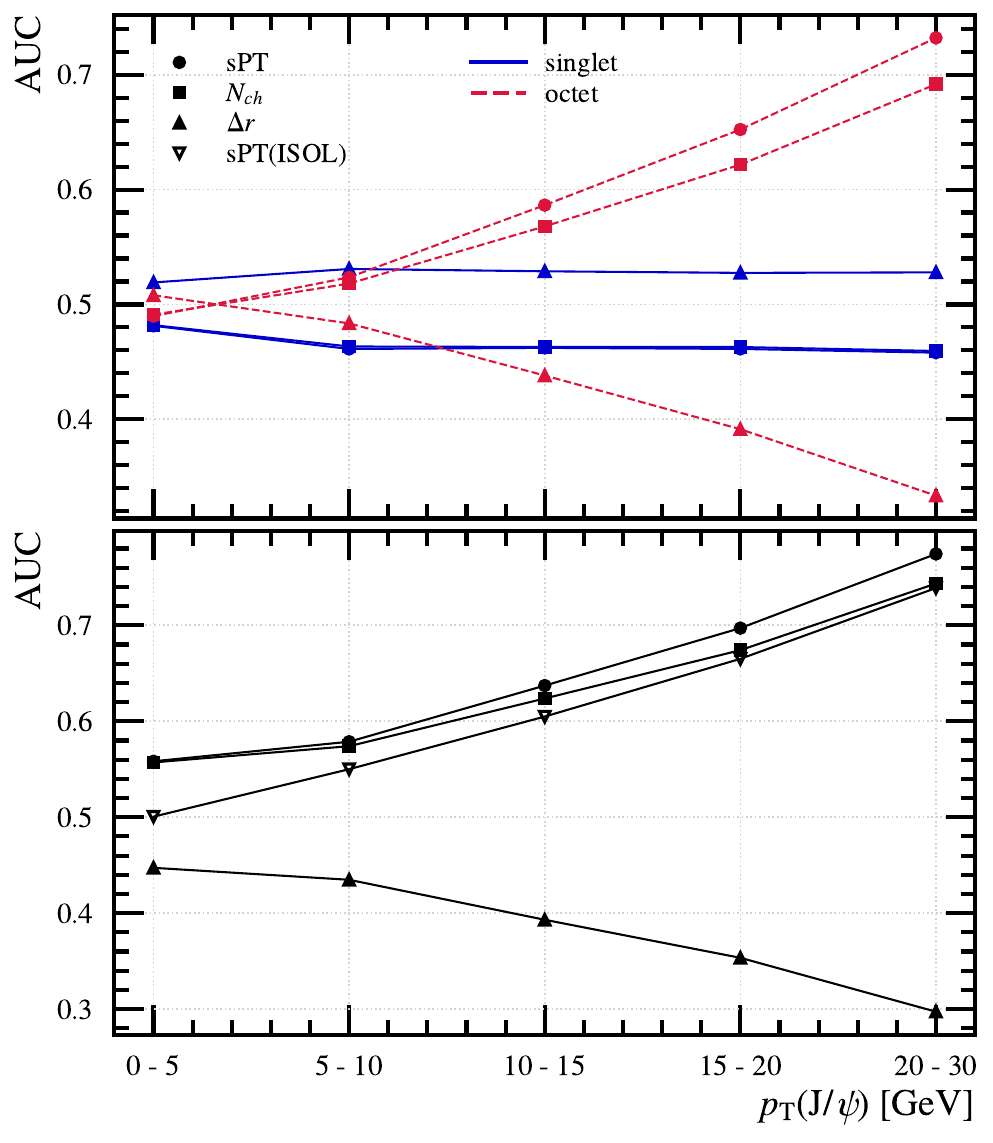}
    \caption{Separation power, quantified by the AUC, as a function of $\ptjpsi$ for a cone radius $R=0.6$. (Top) The task of separating the \TO cone from the \TRANS cone within a singlet (solid blue) or octet (dashed red) sample. (Bottom) The task of discriminating between singlet and octet using the \TO cone. Each marker denotes one observable, with the same convention in both panels.}
    \label{fig:auc}
\end{figure}

The simplest way of separating two classes with a single observable is to apply a threshold to it and assign every event above the threshold to one class and every event below it to the other. For a given threshold this yields two numbers: the fraction of each class that lies above it. Scanning the threshold across the full range of the observable and plotting one fraction against the other traces the receiver operating characteristic (ROC) curve, whose shape quantifies the separation power of the observable.
An observable carrying no information gives equal fractions at every threshold, so its curve follows the diagonal, while a more informative one bends the curve toward the corner where one class is kept and the other is rejected. The area under the curve (AUC) condenses this into a single number, with a value of $0.5$ indicating that the two classes are indistinguishable and a value of $1.0$ indicating a perfect separation. This metric is used here.

Three classification tasks are considered and evaluated for the observables defined in \secref{sec:the_observables}. The first task compares the \TO and \TRANS cones within the singlet sample, which tests whether the two regions are compatible. The second compares the \TO and \TRANS cones within the octet sample, which tests whether \Rad makes the activity in the \TO cone stand out above the \UE. The third compares the \TO cone between the singlet and the octet samples, which tests whether the two production mechanisms can be distinguished with the proposed observables. 
The \ptjpsi dependence of the AUC is shown in the upper panel of \figref{fig:auc} for the first two tasks and in the lower panel for the third. 

For the first task, the AUC shows small deviations from $0.5$, constant as a function of \ptjpsi and similar for every observable. These small deviations reflect the difference between \HR contributions evaluated in the \TO and \TRANS cones, further discussed in \secref{sec:ue_around_jpsi}. 
In the second task, analogous to the former one but performed over the octet sample, \spt is the observable with the highest separation power, followed by \Nch and \drcone. It separates the two cones with an AUC that rises from about $0.55$ at low \ptjpsi to about $0.75$ at high \ptjpsi. This growth is expected, since a more energetic $c\bar c(8)$ emits more radiation, which is also more collimated (see \figref{fig:particles_distance}). 
The third task constitutes a consistency check for the second task, since both access \Rad, the former comparing it against the singlet reference and the latter against the \UE and \HR in \TRANS. The two tasks show the same behavior. 

\subsection{The hadronic activity around the \jpsi}\label{sec:ue_around_jpsi}

\begin{figure}
    \centering
    \includegraphics[width=\linewidth]{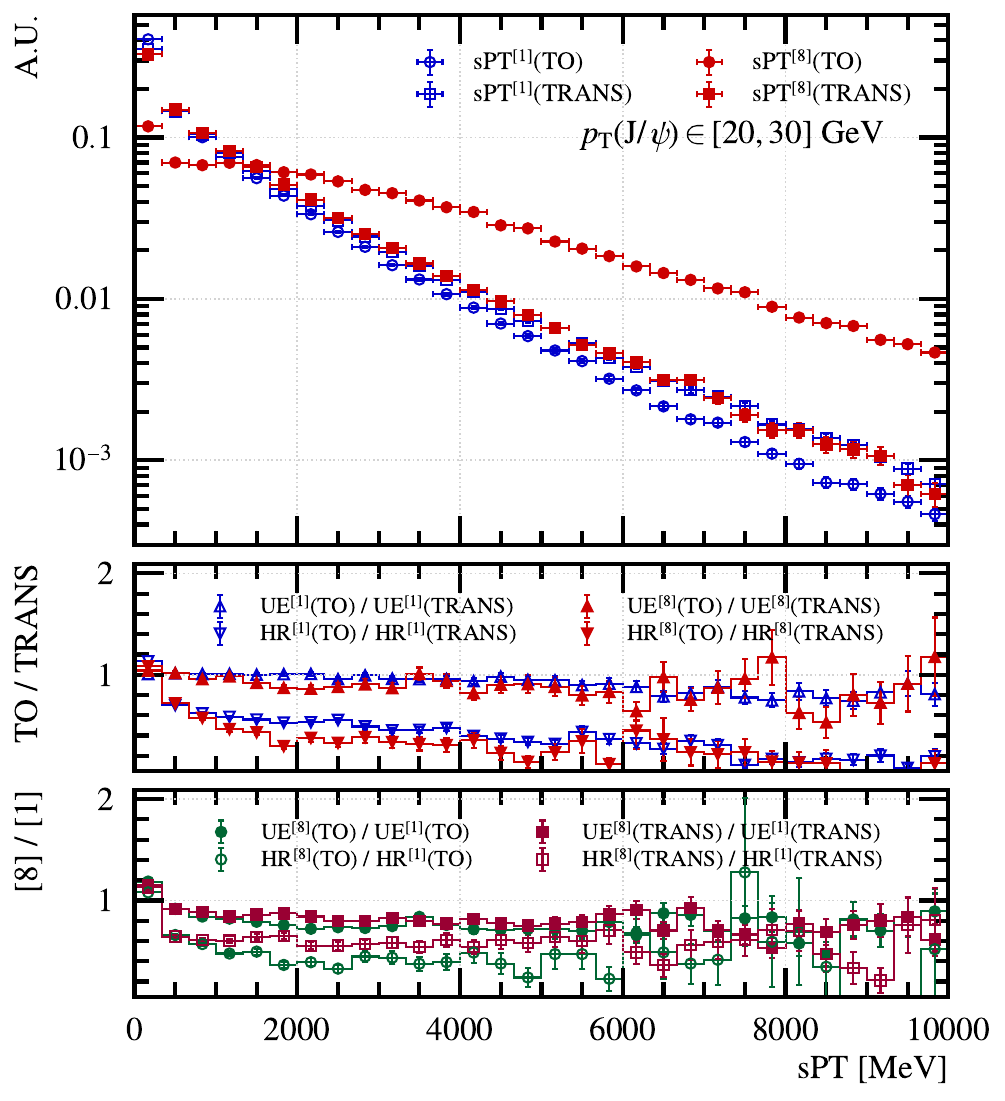}
    \caption{Comparisons of $\spt$ distributions for $R=0.6$ and $\ptjpsi \in 20\text{--}30~\text{GeV}$. (Top) Normalized $\spt$ distributions of \TO and \TRANS for singlet (open blue) and octet (filled red). (Middle) $\TO/\TRANS$ ratios of normalized distributions of \UE\xspace (triangles) and \HR\xspace (inverted triangles) for singlet (open blue) and octet (filled red). (Bottom) Octet-to-singlet ratios of normalized distributions of \UE\xspace (triangles) and \HR\xspace (inverted triangles) for \TO\xspace (filled orange) and \TRANS\xspace (open black). In the lower panels, the component is indicated by the subscript instead of the variable name in Eq.~\eqref{eq:decomposition}.}
    \label{fig:spt}
\end{figure}

\figref{fig:spt} shows several comparisons of the distributions of the most discriminating observable, \spt, at high $\ptjpsi$. 
The top panel shows the normalized \spt distributions of \TO and \TRANS for singlet and octet. In the octet sample, \TO is markedly harder than \TRANS, as expected from the additional \Rad collected by the \TO cone. In the singlet sample, the two distributions are much closer. A small but significant difference remains between $\spt^{\one}(\TO)$ and $\spt^{\one}(\TRANS)$, which is driven by the larger \HR contribution in \TRANS, as seen in the middle panel. There, the \TO-to-\TRANS ratios of the \UE and \HR components behave similarly in the two samples. The lower panel compares the two samples and shows that \UE and \HR have softer spectra in the octet sample than in the singlet sample.

\begin{table}[t]
    \centering
    \setlength{\tabcolsep}{4pt} 
    \begin{tabular}{lccccccc}
        \toprule
        & \multicolumn{3}{c}{singlet} & \multicolumn{4}{c}{octet} \\
        \cmidrule(lr){2-4} \cmidrule(lr){5-8}
        & \UE & \HR & total & \UE & \HR & \Rad & total \\
        \midrule
        \TO   & 960 & 210 & 1170 & 770 & 110 & 2760 & 3640 \\
        \TRANS & 950 & 380 & 1330 & 810 & 200 & 460 & 1470 \\
        \bottomrule
    \end{tabular}
    \caption{Mean $\spt$ of each component in the \TO and \TRANS cones for the singlet and octet samples, for $R=0.6$ and $\ptjpsi \in 20\text{--}30$~GeV. Values in MeV.}
    \label{tab:mean_spt}
\end{table}

The mean \spt of each component is given in \tabref{tab:mean_spt} for \TO and \TRANS. Going from singlet to octet, both the \UE and the \HR means decrease, and they do so in the \TO and the \TRANS cones alike: 
the \UE falls by a factor of about $1.2$ in both cones, and the \HR by roughly a factor of $2$.
\Rad, by contrast, is strongly collimated along the \jpsi, with a mean \spt six times higher in the \TO than in the \TRANS cone. 
As a result, the total activity is far larger in the octet \TO cone than in the singlet one, while the two \TRANS totals remain much closer, with \Rad partly offset by a reduction of \UE and \HR in the octet case.

In summary, the \UE has a softer spectrum in the octet sample than in the singlet sample, and the difference acts in the same way around and transverse to the \jpsi. The \HR behaves in the same way, although its reduction in the octet sample is stronger. This points to a global effect, tied to the color state and energy of the $c\bar{c}$ but not localized in any preferred direction, which acts more strongly on the \HR because of its correlation with the $c\bar{c}$. This global reduction of the \UE and \HR partly compensates for the transverse momentum that \Rad adds to the \TRANS cone, where the total activity ends up close to that of the singlet sample.

\subsection{The octet radiation}\label{sec:octet_rad}

The octet radiation is imprinted on the \TO cone. Two questions are examined further here. The first is whether the distribution of $\spt(\TO)$ encodes the full \Rad spectrum and the second is whether the transverse cones can provide the estimate of the \UE and \HR needed to recover it.

Here, only the CO sample is considered. The distribution of $\spt^{\eight}(\TO)$ is the \Rad spectrum smeared by the \UE and \HR. 
In order to recover the radiation spectrum, an unfolding technique can be applied. It requires the \emph{measured}\footnote{The term \emph{measured} is used here by analogy with the common unfolding task of deconvolving detection effects to obtain the truth distribution, but the observable remains at generator level.} distribution, $\spt^{\eight}(\TO)$, and the response, which records how an event with a given true radiation value $\spt_{\Rad}^{\eight}(\TO)$ is distributed over measured values once \UE and \HR are added. 

As an approximation of \UEHR, $\spt^{\eight}(\TRANS)$ is used, since the activity in the transverse cones is accessible in an experimental measurement. This is compared with the ideal situation in which the response is built with the exact \UEHR in the toward cone, $\spt_{\UEHR}^{\eight}(\TO)$, which serves as a sanity check of the unfolding.

In order to perform the sanity check, the octet sample is split into two halves. The response is built with one half of the events. The other half provides both the measured distribution, $\spt^{\eight}(\TO)$, and the truth target $\spt_{\Rad}^{\eight}(\TO)$ against which the result is compared.

The unfolding is performed with the iterative method of D'Agostini~\cite{DAgostini:1994fjx,Bierwagen:2011vni}, as implemented in \texttt{RooUnfold}~\cite{RooUnfold_1}. The number of iterations controls the balance between bias and noise. A small number keeps the result close to the initial estimate, at the price of some bias, while a large number brings the result closer to the true distribution, at the price of amplified statistical fluctuations. 

\begin{figure}
    \centering
    \includegraphics[width=\linewidth]{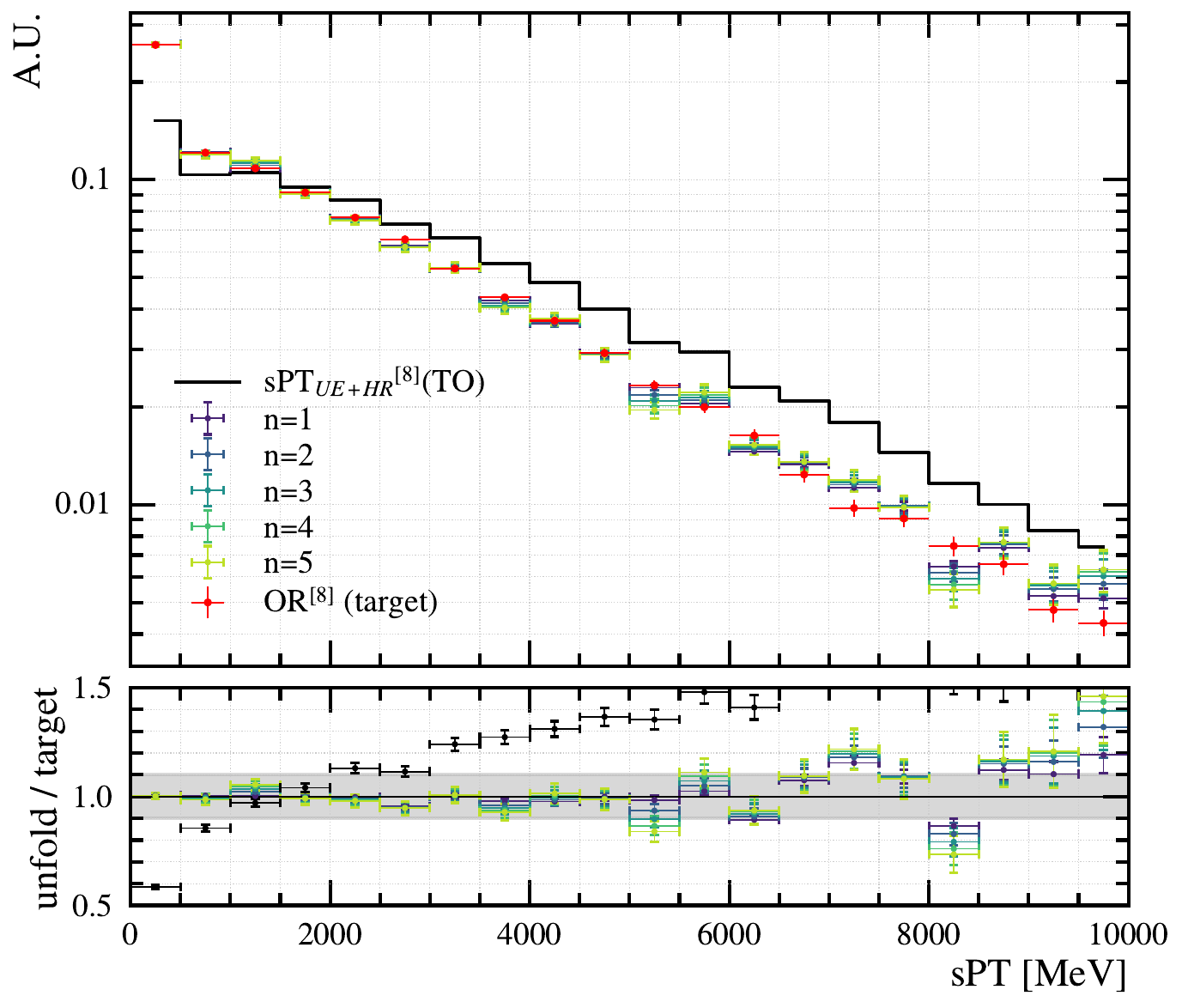}
    \includegraphics[width=\linewidth]{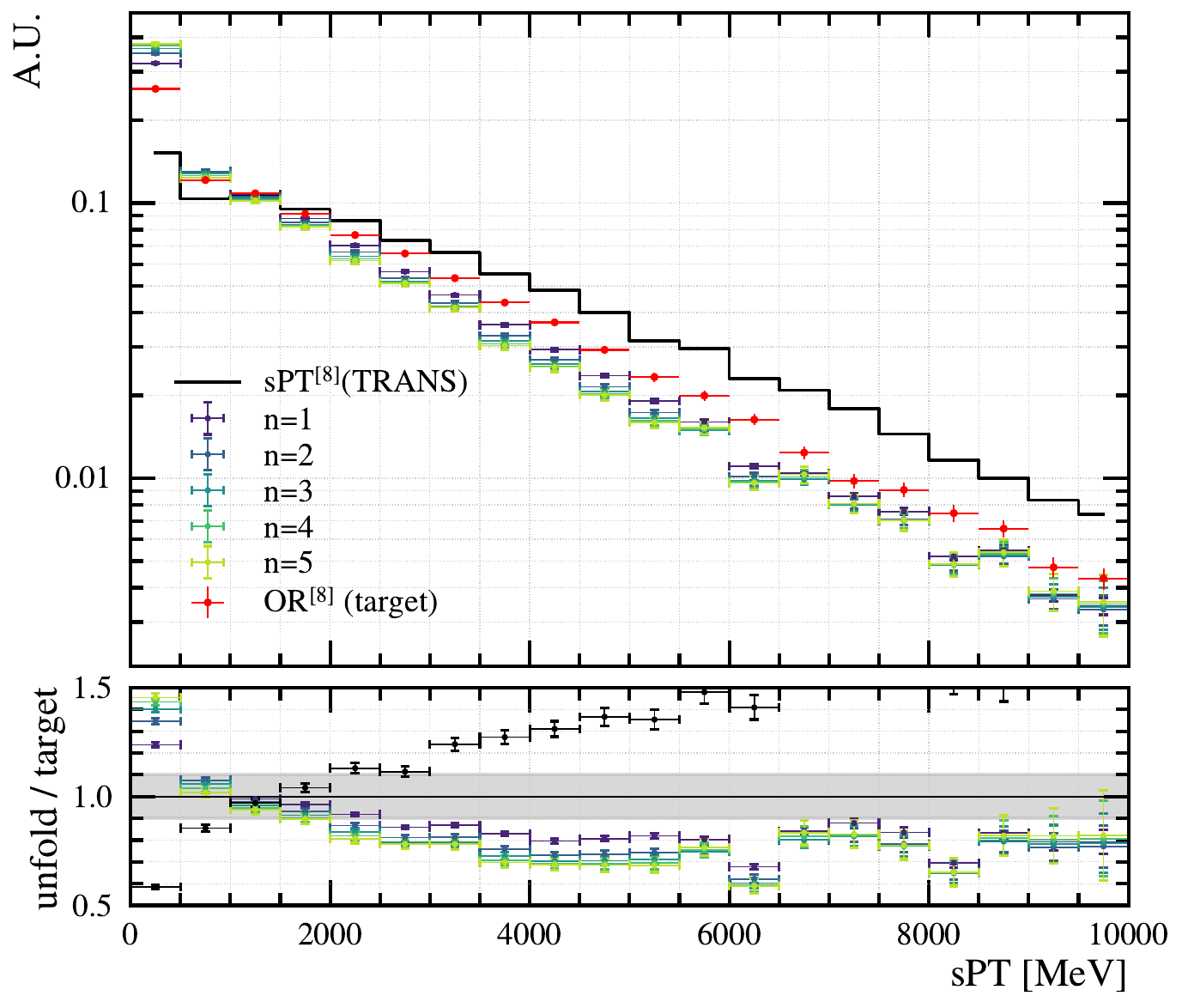}
    \caption{Unfolding of the octet radiation spectrum for $\ptjpsi\in 20\text{--}30$~GeV and $R=0.6$, with the response built with $\spt_{\UEHR}^{\eight}(\TO)$ (top, ideal case) or with $\spt^{\eight}(\TRANS)$ (bottom). In each figure, the main panel shows the measured distribution $\spt^{\eight}(\TO)$ (black line), the unfolded results for $n$ iterations (colored markers) and the truth target $\spt_{\Rad}^{\eight}(\TO)$ (red markers). The lower panel shows the ratio of the unfolded results to the truth. The gray band marks a deviation of $10\%$ from unity.}
    \label{fig:unfolding}
\end{figure}

Results are quoted for consecutive numbers of iterations $n$, up to $n=5$, and are shown in \figref{fig:unfolding} for $\ptjpsi\in 20 \text{--} 30~\text{GeV}$. The closure is quantified by the reduced $\chi^2$ between the unfolded and the true radiation spectra, given in \tabref{tab:route2_closure} for every \ptjpsi interval. The unfolding based on the true octet  $\spt_{\UEHR}^{\eight}(\TO)$ gives $\chi^2$ values of order unity in every \ptjpsi interval 
and these values stay nearly constant as $n$ grows. The unfolding considering $\spt^{\eight}(\TRANS)$ behaves differently: its reduced $\chi^2$ is one to two orders of magnitude larger. It is smallest at $n=1$ in every interval, and increases with further iterations, saturating in the highest \ptjpsi intervals.
This is expected, since $\spt^{\eight}(\TRANS)$ does not describe $\spt_{\UEHR}^{\eight}(\TO)$. For $\ptjpsi\in 20\text{--}30$~GeV, the mean of the former exceeds that of the latter by about $70\%$ (see \tabref{tab:mean_spt}). According to the origin of the particles in the simulation, about $80\%$ of this excess comes from \Rad reaching the transverse cones, and the remaining $20\%$ from the larger \UE and \HR activity in \TRANS. For higher values of $n$, the unfolding drives the result closer to a distribution that would have $\spt^{\eight}(\TRANS)$ as the true \UEHR.

\begin{table}[t]
    \centering
    \setlength{\tabcolsep}{3.5pt}
    \resizebox{\linewidth}{!}{%
    \begin{tabular}{llccccc}
        \toprule
        \ptjpsi~[GeV] & Measured & $n=1$ & $n=2$ & $n=3$ & $n=4$ & $n=5$ \\
        \midrule
        \multirow{2}{*}{$0\text{--}5$}   & $\spt^{\eight}(\TRANS)$ & {30.2} & 70.4 & 104.8 & 133.4 & 157.8 \\
                                 & $\spt_{\UEHR}^{\eight}(\TO)$     & {0.89} & 0.93 & 0.93  & 0.92  & 0.92  \\
        \midrule
        \multirow{2}{*}{$5\text{--}10$}  & $\spt^{\eight}(\TRANS)$ & {42.6} & 96.6 & 140.4 & 174.4 & 201.0 \\
                                 & $\spt_{\UEHR}^{\eight}(\TO)$     & 0.80 & 0.60 & 0.51 & {0.48} & 0.48 \\
        \midrule
        \multirow{2}{*}{$10\text{--}15$} & $\spt^{\eight}(\TRANS)$ & {18.5} & 40.3 & 55.3  & 64.7  & 70.5  \\
                                 & $\spt_{\UEHR}^{\eight}(\TO)$     & 1.65 & {1.60} & 1.69 & 1.82 & 1.95 \\
        \midrule
        \multirow{2}{*}{$15\text{--}20$} & $\spt^{\eight}(\TRANS)$ & {19.7} & 36.1 & 43.8  & 46.6  & 46.9  \\
                                 & $\spt_{\UEHR}^{\eight}(\TO)$     & 1.89 & {1.71} & 1.77 & 1.89 & 2.02 \\
        \midrule
        \multirow{2}{*}{$20\text{--}30$} & $\spt^{\eight}(\TRANS)$ & {26.9} & 41.1 & 44.5  & 44.0  & 42.4  \\
                                 & $\spt_{\UEHR}^{\eight}(\TO)$     & 1.15 & {1.03} & 1.06 & 1.12 & 1.18 \\
        \bottomrule
    \end{tabular}}
    \caption{Closure of the unfolding, quantified by the reduced $\chi^2$ between the unfolded and the true radiation spectra, for each measured distribution, number of iterations $n$ and interval of \ptjpsi, with a cone radius $R=0.6$.}
    \label{tab:route2_closure}
\end{table}

The cones transverse to a produced quarkonium are therefore not a neutral estimate of the activity unrelated to its production. The activity they contain includes a contribution from the \Rad, which exists only for octet production. Hence, the bias of this estimate depends on the production mechanism under study.
This applies to any analysis that subtracts the transverse activity from the activity around a quarkonium. An estimate of \UEHR in the toward region taken from simulation would avoid this bias, but the unfolded \Rad spectrum would then be as model dependent as a direct comparison of the measured distributions with the models, and would carry the additional uncertainties of the unfolding. This motivates the measurement of the $\spt(\TO)$ and $\spt(\TRANS)$ distributions as model-independent experimental observables, as discussed in \secref{sec:application}.


\section{Towards an application to data}\label{sec:application}

The results of \secref{sec:sensitivity} indicate that the activity around the \jpsi is best exploited through the \spt distributions in the \TO and \TRANS cones. The proposed measurement consists of the distributions of $\spt(\TO)$ and $\spt(\TRANS)$ for prompt \jpsi mesons in \ptjpsi intervals, corrected for detector effects to the level of the final-state charged particles, with a fiducial selection similar to that of \secref{sec:hadronic_activity}. The \Nch distributions in the same cones can be obtained at little additional cost. 

The two regions probe complementary aspects of the activity. The \TO cone is sensitive to the \Rad close to the \jpsi, on top of the \UE and \HR. The \TRANS cones are dominated by the \UE and \HR, and are sensitive to the \Rad emitted at wide angles. The \ptjpsi dependence of both distributions further tests how the \Rad becomes collimated as the $c\bar{c}$ pair becomes more energetic. 

The experimental uncertainties of the measurement would include those from the correction of the \spt and \Nch distributions for detector effects. Uncertainties on the production models, such as those of the LDMEs or of the description of the \Rad, would affect the interpretation of the measurement but not the measured distributions. The latter can be compared directly with the models. In this context, a model consists of the fraction of \jpsi mesons produced through CO states as a function of \ptjpsi, for instance from the CS and CO cross sections given by an LDME set, a description of the \Rad, such as the octet shower of \pythia~\cite{Cooke:2023ldt}, and a tune of the \UE and of the parton shower. Feed-down from excited charmonium states must also be included in the models, since its decay products contribute to the activity around the \jpsi.

\section{Conclusions}\label{sec:conclusions}

A generator-level study was carried out to assess how much information about the \jpsi production mechanism is carried by the hadronic activity surrounding it. Two samples of direct \jpsi mesons in proton--proton collisions at $\sqrt{s}=13$~TeV were simulated, one produced from a $c\bar{c}$ pair in the \singlet state and one in the \octetSone state. 
The short-distance creation of the pair was computed within lowest-order NRQCD with \ho, and the rest of the event, including the shower of the octet state, was handled by \pythia. 
The activity was characterized with final-state charged particles in an acceptance that mimics the LHCb detector, inside a cone of radius $R=0.6$ centered on the \jpsi and two cones transverse to it. Since the origin of every particle is known in the simulation, the activity in each cone was split into underlying event, hard radiation from the recoiling gluon and, in the octet sample, octet radiation. 

Among the observables considered, the scalar sum of the transverse momenta of the charged particles in the cone centered on the \jpsi provides the best separation between singlet and octet. Its separation power grows with \ptjpsi, 
as a more energetic $c\bar{c}(8)$ emits more radiation in a more collimated way. 
In the singlet sample, the activity in the toward and transverse cones is almost compatible, with small differences coming from the larger contribution of the hard radiation in the transverse cones. 
In the octet sample, the octet radiation is concentrated around the \jpsi. Nonetheless, a non-negligible part of it reaches the transverse cones. 

The leakage of the octet radiation into the transverse cones has direct consequences for their usa as an estimate of the activity unrelated to the production mechanism. 
When the underlying event and hard radiation in the toward cone are estimated with the transverse cones, the unfolding of the octet radiation fails, mainly because of the octet radiation reaching these cones.
Around a quarkonium, the transverse cones are not a neutral estimate of the background, since their bias depends on the production mechanism under study.
This applies to any analysis that subtracts the transverse activity from that around a quarkonium. An estimate of the background taken from simulation avoids this bias, but makes the result as model dependent as a direct comparison with the models. 

For these reasons, the proposed measurement is that of the scalar-sum distributions in the toward and transverse cones themselves, for prompt \jpsi mesons in intervals of \ptjpsi and corrected for detector effects. 
These distributions can be compared directly with models, each defined by a color-octet fraction, a description of the octet radiation, and a tune of the underlying event and the parton shower. 
The toward cone probes the octet radiation close to the \jpsi, the transverse cones probe it at wide angles, and the \ptjpsi dependence probes how it becomes collimated. The same strategy extends naturally to other quarkonium states.

The study relies on a simplified scenario, with production at lowest order in NRQCD, a single color-octet channel, direct \jpsi production only, and no detector simulation.
It could be extended to alternative descriptions of the octet radiation, to the \octetSzero and \octetP channels weighted by their LDMEs, and to prompt production including feed-down from excited charmonium states.

\section*{Declarations}

\paragraph{Funding}
No funding was received for conducting this study.

\paragraph{Competing interests}
The authors have no competing interests to declare that are relevant to the content of this article.

\paragraph{Code availability}
The code used in this study is available from the corresponding author on reasonable request.

\paragraph{Data availability}
The data used in this study is available from the corresponding author on reasonable request.

\bibliography{main_bib}

\end{document}